\pdfoutput=1
\documentclass[10pt,twocolumn,letterpaper]{article}

\usepackage[pagenumbers]{cvpr}

\usepackage{booktabs}
\usepackage{colortbl}
\usepackage{graphicx}
\usepackage{amsmath}
\usepackage{capt-of}

\definecolor{cvprblue}{rgb}{0.21,0.49,0.74}
\usepackage[pagebackref,breaklinks,colorlinks,allcolors=cvprblue]{hyperref}
\hypersetup{pdftitle={Dance Like Nobody's Listening: Wrong-Music Controls for the Beat Alignment Score},
  pdfauthor={Mateusz Modrzejewski, \L{}ukasz Neumann}}

\title{Dance Like Nobody's Listening:\\Wrong-Music Controls for the Beat Alignment Score}

\author{Mateusz Modrzejewski \qquad {\fontencoding{T1}\selectfont\L}ukasz Neumann\\
Institute of Computer Science, Warsaw University of Technology\\
{\tt\small \{mateusz.modrzejewski, lukasz.neumann\}@pw.edu.pl}
}

\begin{document}
\twocolumn[{%
\renewcommand\twocolumn[1][]{#1}%
\maketitle
\begin{center}
  \includegraphics[width=\linewidth]{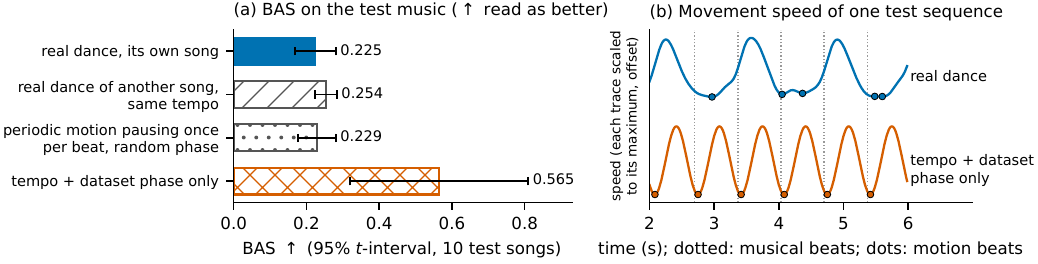}
  \captionof{figure}{\textbf{A motion that never receives the test music scores 2.5 times as high as real dances.} (a) Beat alignment scores (BAS) on AIST++ under Bailando's protocol. The periodic motion uses only tempo and dataset phase. (b) Its speed trace shows pauses aligned with the musical beats.}
  \label{fig:teaser}
\end{center}
\vspace{0.5em}
}]
\begin{abstract}
Beat alignment is widely used to evaluate music-to-dance generation.
However, we find that high scores can be obtained from the tempo and a phase estimated from other recordings: on AIST++, a periodic motion that never receives the test music scores 2.5 times as high as recorded dances under a standard protocol.
We trace this effect to a shared beat grid: another song at the same tempo scores as high as a dance's own music, and delaying each song and its dances by a different offset restores the correct music's advantage.
We therefore propose two simple measures that test whether generated dances follow their input music.
The first measures alignment above tempo-matched metronomes on delayed music, removing credit for shared phase.
The second tests whether delaying the music shifts the generated dance's timing accordingly.
We validate both measures on four released generators using AIST++ test songs and 100 external tracks.
We show that our measures correctly reject the music-blind periodic motion despite its high conventional score.
We find that only one of the four generators, EDGE, passes both tests: its dances align better with the music than with metronomes and adjust their timing to follow the delayed music.
Together, the measures enable more robust evaluation by testing whether dances align with the input music and adjust when its timing changes.
\end{abstract}

\section{Introduction}
\label{sec:intro}

Music-to-dance generation produces 3D human motion from a piece of music, and most models are compared on AIST++~\cite{Li2021AIChoreographer}.
Their rhythm is evaluated with the beat alignment score (BAS)~\cite{Li2021AIChoreographer}.
BAS finds the moments where the movement of the dance slows down, the motion beats, and measures how close they lie to the musical beats.
However, recent models score above the real dances they are trained on, and the authors of the generator EDGE~\cite{Tseng2023EDGE} report fundamental issues with the metric.
Interpreting such scores requires knowing how much of BAS a motion can obtain without the music it is scored against.
Two papers report the score for randomly paired music~\cite{Li2021AIChoreographer,Feng2023RobustDancer}, but neither controls the tempo or the beat phase of the wrong music.

We therefore measure what BAS rewards on the 1,408 real dances of AIST++.
We score each dance against its own music and against five kinds of wrong music: another song at the same tempo, another song of the same genre (which on AIST++ has another tempo), any other song, a metronome at the song's tempo, and the song's own beats shifted by half a beat.
We find that another song at the same tempo scores as high as the dance's own music, while the four other kinds of wrong music lower the score (\cref{fig:controls}).
We compute the score with the public code of Bailando~\cite{Siyao2022Bailando}, a generator trained on AIST++, because most papers take their ground-truth value from Bailando.
We trace the same-tempo result to the music of AIST++: BAS uses the music only through its beat times, and songs of one tempo in AIST++ place their beats at nearly the same times.
To test this explanation, we delay each song and its dances by an offset of their own, which keeps every dance in time with its song and breaks the beat grid that the songs share.
The same-tempo song then scores 0.061 lower than the dance's own music on the same frames, more than the 0.045 that an unrelated song loses (\cref{tab:controls}).
The earlier tie therefore came from the shared grid rather than the music.

A shared beat grid implies that a high score can be obtained without the test music (\cref{fig:teaser}).
We construct a periodic motion that pauses once per beat, using only the labeled tempo and a beat phase estimated from songs outside the test set.
Under Bailando's evaluation protocol (its test sequences, beats and frame rate), this motion scores 2.5 times as high as the real dances.
We also find that the ground-truth score itself changes with the beat tracker, the frame rate and the list of test sequences (\cref{tab:settings}).

This leads us to conclude that BAS alone cannot show whether a generated dance follows its input music.
We therefore propose two measures that keep BAS, need no training and need no reference dance for the music being tested.
Both rest on one idea: delaying the music moves its beats off the shared grid, so only a dance that responds to its input stays aligned.
The first, \emph{alignment above chance}, is the score of a dance against its music minus its score against metronomes at the same tempo with random phases.
We compute it on dances generated for music delayed by a fraction of a beat, so that the beat phase shared across the dataset receives no credit.
The second, the \emph{timing response}, delays the input music by fractions of a beat, generates the dance again and measures whether the timing of the dance shifts with the delay.
We validate both measures on motions whose relation to the music is known.
The real dances of all 60 songs, delayed with their music, score above zero on both measures.
The periodic motion, despite its high BAS, scores below zero on the first and zero on the second.

We then apply both measures to four released generators, Bailando, EDGE, TM2D~\cite{Gong2023TM2D} and Danceba~\cite{Fan2025Align}, on the 10 AIST++ test songs and on 100 tracks of music outside AIST++.
We find that only EDGE passes both: its dances align better with the delayed music than with metronomes, and their timing shifts with the delay.
Both findings hold on the 100 external tracks with either way of delaying the audio.
On these tracks, EDGE also exceeds the other three generators on both measures (\cref{tab:generators}).
None of the other generators shows a timing response on the external tracks.
When we switch off EDGE's music input, its BAS on external tracks does not change, while both measures fall.
Together, the two measures enable an evaluation that tests whether a dance aligns with its input music and adjusts when the timing of that music changes.

This paper makes three contributions.
First, we identify and test experimentally the shared beat timing behind the high scores of same-tempo controls on AIST++.
To the best of our knowledge, this is the first study of tempo- and phase-controlled wrong-music pairings for BAS in music-to-dance generation.
Second, we construct a music-blind control, a periodic motion that uses only the labeled tempo and the dataset phase.
It scores 2.5 times as high as the recorded dances under the same evaluation, which shows that a high BAS does not require the test music.
Third, we propose two simple measures, alignment above chance on delayed music and the timing response, that distinguish alignment with a rhythmic grid from response to the input music.
We validate their usefulness for more robust evaluation on reference motions, four released generators and external music.

\section{Related Work}
\label{sec:related}

\paragraph{Music-to-dance generation.}
After early work on long dances~\cite{Huang2020DanceRevolution}, AIST++ and its cross-modal transformer~\cite{Li2021AIChoreographer} gave the field a common dataset and a set of metrics.
Bailando~\cite{Siyao2022Bailando} quantizes dance into a choreographic memory and fine-tunes with an actor-critic reward for beat alignment.
EDGE~\cite{Tseng2023EDGE} generates dances with a diffusion model conditioned on Jukebox features and adds editing.
Later work adds text conditioning~\cite{Gong2023TM2D}, cascaded diffusion~\cite{Qi2023DiffDance}, long-form generation~\cite{Li2024Lodge}, larger datasets~\cite{Li2023FineDance}, open-vocabulary conditioning~\cite{Zhang2025OpenDance}, retrieval~\cite{Huang2025MotionRAG}, rhythm-aware features~\cite{Fan2025Align}, mixtures of tempo experts~\cite{Lyu2025Tempo} and other conditioning~\cite{Yang2026TokenDance,Guo2026FFMT,Wang2023MIDGET,Zhang2024BADM,Yang2025MEGADance}.
Most of these papers report BAS on AIST++ beside a ground-truth value.
Twelve reuse Bailando's value of 0.2374, and nine of these report a higher score for a generated dance than for the real dances.
The score also decides comparisons: of 24 papers since 2023 that report BAS, 20 report their own method as the best generator on at least one test set.

\paragraph{Evaluating dance generation.}
AIST++ introduced Fr\'echet distances on kinetic and geometric features, a diversity score, and BAS~\cite{Li2021AIChoreographer}.
The original definition averages over motion beats~\cite{Li2021AIChoreographer}, and the public code of Bailando averages over music beats~\cite{Siyao2022Bailando}, which EDGE follows~\cite{Tseng2023EDGE}.
The paper that introduced AIST++ reported one lower bound, the score of the dataset under randomly paired music~\cite{Li2021AIChoreographer,Zhou2024QEAN}, and Robust Dancer~\cite{Feng2023RobustDancer} reports a second.
EDGE~\cite{Tseng2023EDGE} proposed a physical foot contact score and a user study, and it noted that BAS scores EDGE above the ground truth.
For dancing robots, a motion that moves at the tempo of the song scores close to human dance on BAS~\cite{Ahn2024Dance}.
In dance-to-music generation, Dyna2Music~\cite{Sun2026Dyna2Music} compares generated music against the matched dance and against beat grids of other tracks, a matched-minus-mismatched design close to ours in the reverse direction, and it observes that raw BAS depends on the density of the reference beats.
MotionBeat~\cite{Wang2025MotionBeat} trains music representations with tempo-aware and beat-jitter negatives, pairings of the kind that we use for calibration.
MDSC~\cite{Zhou2023MDSC} scores the consistency of style between music and dance, and TMD-Bench~\cite{Yang2026TMDBench} proposes rhythm measures for music and dance generated together.
Our study identifies a cause of the weakness, the beat grid shared by songs of one tempo, and keeps BAS: it combines wrong-music controls, a music-blind periodic motion and a test of response to controlled changes in audio timing.

\paragraph{Controls for evaluation metrics.}
A control for a metric that compares two signals breaks their pairing and measures what remains.
Beat-tracking evaluation applies this principle when it scores a tracker by its information gain over an unrelated beat sequence~\cite{Davies2011BeatEval}.
We subtract a random-phase metronome at the song's tempo instead, because BAS, unlike information gain, rewards the beat phase.
In gesture generation, raters judge the same motion paired once with its own speech and once with the speech of another clip~\cite{Nagy2026Mismatch}.
A rating that does not change between the two is not measuring the pairing.
Audio-visual synchronization breaks the pairing in time, either by searching over offsets between a video and its sound~\cite{Chung2016SyncNet} or by shifting real audio against real head motion~\cite{Xu2024VASA1}.
Our timing response instead shifts the audio given to the generator and measures the motion that it then produces.

\section{Method}
\label{sec:method}

Our method has two parts: controls that diagnose what BAS rewards (\cref{sec:controls}), and two measures that test whether a generated dance follows its input music (\cref{sec:measures}).

\subsection{Beat alignment and its controls}
\label{sec:controls}

\paragraph{The beat alignment score.}
Let $x_t \in \mathbb{R}^{24\times 3}$ be the positions at frame $t$ of the 24 joints of the SMPL body model, a standard skeleton for human motion, and let $x_{t,j}$ be the position of joint $j$.
The kinetic velocity is the mean distance that a joint moves between two frames, $u_t = \frac{1}{24} \sum_{j} \lVert x_{t+1,j} - x_{t,j} \rVert_2$, and $v_t$ is $u_t$ smoothed with a Gaussian filter of width 5 frames.
The motion beats $\mathcal{D}$ are the set of frame indices $t$ at which $v_t$ has a local minimum, where the movement slows down, and the musical beats $\mathcal{M}$ are the set of beat times of the music, also as frame indices.
The score is
\begin{equation}
  \mathrm{BAS}(\mathcal{M}, \mathcal{D}) = \frac{1}{|\mathcal{M}|} \sum_{m \in \mathcal{M}} \exp\!\left(-\frac{\min_{d \in \mathcal{D}} (m - d)^2}{2\sigma^2}\right),
  \label{eq:bas}
\end{equation}
with $\sigma = 3$ frames, as in the public implementation of Bailando~\cite{Siyao2022Bailando}, which is 50 ms at 60 frames per second and 100 ms at 30.
The music enters the score only through the beat times $\mathcal{M}$.
The paper that introduced AIST++ and its model FACT~\cite{Li2021AIChoreographer} averages over the motion beats instead, and we report that direction beside ours.

We detect the musical beats of every recording with the dynamic-programming beat tracker of librosa~\cite{McFee2015librosa,Ellis2007BeatTracking}, started at the tempo stated in the AIST music identifier, with a tightness of 100, as in the baseline features of EDGE~\cite{Tseng2023EDGE}.

\paragraph{Wrong-music controls.}
For a dance $i$ with motion beats $\mathcal{D}_i$, we write $\mathrm{BAS}(a)$ for $\mathrm{BAS}(\mathcal{M}_a, \mathcal{D}_i)$, the score against the beats of an audio $a$.
We compute it for the dance's own music $a_i$ and for five kinds of wrong music: (i) another song at the same tempo from a different genre (\emph{same tempo}), (ii) another song of the same genre, which on AIST++ always has another tempo (\emph{same genre}), (iii) any song other than $a_i$ (\emph{any song}), (iv) beats at the tempo of $a_i$ with a phase drawn uniformly over one beat period (\emph{metronome}), and (v) the beats of $a_i$ shifted by half a beat period (\emph{half-beat shift}).
For the three song controls and the metronome, we draw up to 10 instances per dance and average their scores.
The half-beat shift and the metronome use the beat period that the tracker finds in the song.
Every beat set is restricted to the same frames, from the earliest to the latest beat of the dance's own music.
The \textbf{drop} under control $c$ is $\Delta_c = \mathrm{BAS}(a_i) - \mathrm{BAS}(c)$, averaged over dances, and we refer to it as the drop in the rest of the paper.

\paragraph{Breaking the shared beat grid.}
To test whether beat times shared between songs explain the result of a control, we delay every song, together with its dances, by a random offset of its own, drawn uniformly over one beat period.
Each dance stays in time with its own song, and two songs at the same tempo no longer share their beat times.
We then recompute the same-tempo drop on the same frames.

\paragraph{Music-blind motions.}
Bailando's protocol scores its 40 test sequences against its own musical beats at 60 frames per second, with the first $L$ frames of the music for a dance of $L$ frames.
Under this protocol, we score four motions that never use the test music:
(1) a real dance of another song at the same tempo and another genre,
(2) a real dance of any other song,
(3) a periodic motion in which all joints move together and pause once per beat at the tempo stated in the song's file name, with a random phase, and
(4) the same periodic motion with its pauses at the dataset phase, the median of the beat phases of the 50 songs outside the test set.
The real dances are cut to the length of the test sequence (up to 10 per sequence).

\subsection{Proposed measures}
\label{sec:measures}

The controls show that BAS on AIST++ can be obtained from the tempo and a beat phase that the songs share (\cref{sec:same-tempo,sec:grid,sec:blind}).
We therefore propose two measures that test whether a generated dance depends on the music that the generator receives.
Both measures are simple: they keep BAS and need neither training nor a reference dance for the music being tested.

\paragraph{Alignment above chance.}
The alignment above chance of a dance is its BAS against its own music minus its mean BAS against 10 tempo-matched metronomes with random phases, on the same frames.
The metronomes keep the tempo and discard the beat phase of the recording.
On a dataset whose songs share a beat phase, however, a motion that reproduces this phase scores above the metronomes without the music.
We therefore delay the input audio by 1/4, 1/2 and 3/4 of a beat, generate a dance for each delay, and average the alignment above chance of the three dances, each scored against the delayed beats.
A delay moves the beats away from the dataset phase, so the shared phase receives no credit.

\paragraph{Timing response.}
A generator that follows its music should shift its motion when the music shifts, a property known as shift equivariance.
For a song with beat period $P$, we delay the audio by $kP/4$ for $k = 0, \dots, 3$ and generate a dance under each delay.
Let $S_{k\ell}$ be the BAS of the dance generated under delay $k$ against the beats of delay $\ell$.
The response score is the mean of the diagonal minus the mean of the off-diagonal,
\begin{equation}
  R = \frac{1}{4}\sum_{k} S_{kk} - \frac{1}{12}\sum_{k \neq \ell} S_{k\ell},
  \label{eq:response}
\end{equation}
computed on frames that every delay covers.
A generator that returns the same dance under every delay has identical rows and $R = 0$ exactly, whatever its BAS.

A dance can follow the music with a constant lag.
We therefore recompute $R$ with every beat reference shifted by a lag $d$, for the eight lags from $-P/2$ to $3P/8$ in steps of $P/8$, and take $R^* = \max_d R(d)$.
Searching over lags can also reward changes in the motion that are unrelated to the audio delay, and we remove this credit by permuting the delay labels.
The four delay labels can be assigned to the four generated dances in $4! = 24$ ways, and only one assignment, $\pi_0$, gives every dance the delay it was generated under.
Let $R^*_\pi$ be the result of the lag search when the dance generated under delay $k$ is treated as the dance of delay $\pi(k)$.
The \emph{net timing response} is the value under the true assignment minus the mean over the 23 others, $R_{\mathrm{net}} = R^*_{\pi_0} - \frac{1}{23} \sum_{\pi \neq \pi_0} R^*_{\pi}$.
Below, the timing response of a generator refers to this net value (Algorithm~1).

\begin{figure}[t]
  \footnotesize
  \hrule\vspace{2pt}
  \textbf{Algorithm 1.} Net timing response of a generator on one song.
  \vspace{2pt}\hrule\vspace{2pt}
  1. With beat period $P$, delay the audio by $kP/4$ for $k = 0, \dots, 3$ and generate a dance from each delayed audio.\\
  2. For each of eight lags $d$, score every dance against the beats of every delay, shifted by $d$, to get $R(d)$ by \cref{eq:response}. Keep $R^* = \max_d R(d)$.\\
  3. Repeat step 2 with the four dances assigned to the four delays in each of the 23 other ways.\\
  4. Return $R^*$ of the true assignment minus the mean of the 23 other values.
  \vspace{2pt}\hrule
\end{figure}

\paragraph{Delaying the audio.}
By default a delay prepends silence of the delay's length to the audio.
To check that a result does not depend on this choice, we also shift the audio by trimming the same length from its start.
As an upper reference for both measures, we use a \emph{tracker-driven} periodic motion, which pauses at the beats that a tracker finds in the delayed audio and so follows the input by construction.

\section{Experimental Setup}
\label{sec:setup}

\paragraph{Data.}
AIST++~\cite{Li2021AIChoreographer} provides SMPL motion at 60 frames per second for 1,408 dance sequences, basic choreographies and longer advanced dances, recorded to 60 songs of the AIST Dance Video Database~\cite{Tsuchida2019AIST}, six songs for each of ten genres.
The six songs of a genre have six tempos: nine genres use 80 to 130 beats per minute in steps of 10, and House uses 110 to 135 in steps of 5.
The 71 dances to the three House songs at 115, 125 and 135 beats per minute have no same-tempo song in another genre, so the same-tempo control uses the other 1,337 dances.
The tempo tracked by librosa agrees with the tempo in the file name within 2.3\% for 54 songs and differs by 22 to 36\% for the other 6 (kept).

\paragraph{External music.}
Neither proposed measure needs a reference dance for the music being tested, so we also run the generators on music outside their AIST++ training data.
We use the Ballroom dataset~\cite{Gouyon2006Tempo}, 698 excerpts of about 30\,s in eight dance styles, with its published beat annotations~\cite{Krebs2013BallroomBeats}.
We select 100 excerpts in proportion to the number of excerpts per style, in a fixed pseudo-random order per style.

\paragraph{Reproduction.}
Our implementation of \cref{eq:bas} follows the public code of Bailando~\cite{Siyao2022Bailando} step by step, and we apply it to the 40 released test sequences, which cover 10 songs, with the joint positions and musical beats that Bailando provides.
The mean ground-truth score on these 40 sequences is 0.2247, and Bailando's own scoring script gives the same value on every sequence.
The same script reproduces the score that Bailando reports for its released model, 0.2332, from the released outputs, but not the reported ground truth of 0.2374.
The public files lack the joint files behind that value.

\paragraph{Generators.}
We use the released AIST++ checkpoints of Bailando~\cite{Siyao2022Bailando}, before and after its actor-critic fine-tuning for beat alignment, EDGE~\cite{Tseng2023EDGE}, the music-only model of TM2D~\cite{Gong2023TM2D} and Danceba~\cite{Fan2025Align}, with their own feature extraction recomputed from each audio file.
Bailando, TM2D and Danceba require a seed pose as an input, a pose code of a real dance from which the generated dance starts, and EDGE requires none.
On the external tracks, which have no dances, the seed pose comes from an AIST++ test dance.
In the main runs the seed pose is the same under every delay, and \cref{sec:external} shows that other seed poses explain none of the difference from EDGE on the external tracks.
Bailando and Danceba return one dance per input.
For EDGE and TM2D we draw four samples, each with the same random seed under every delay, compute both measures for each sample, and average them.
All generated dances are scored at 60 frames per second, with EDGE's 30 frames per second output interpolated.

\paragraph{Statistics.}
The 1,408 dances share 60 songs, so for the controls we report 95\% bootstrap intervals that resample whole songs (10,000 resamples).
For the 10 AIST++ test songs of the generators, we report 95\% $t$-intervals over the song means.
The 100 external tracks are our confirmatory test.
There we use one-sided signed-rank tests over tracks and designate six primary comparisons, EDGE above zero, above Bailando's released model and above TM2D on each measure, corrected with Holm's method.
We say that a generator \emph{passes} a measure when the measure is above zero on the external tracks under this test.

\section{Results}
\label{sec:results}

We first examine what BAS rewards on real dances (\cref{sec:same-tempo,sec:grid,sec:blind,sec:settings}), then validate the two measures (\cref{sec:validation}) and apply them to the generators (\cref{sec:generators,sec:external}).

\begin{figure*}[t]
  \centering
  \includegraphics[width=\linewidth]{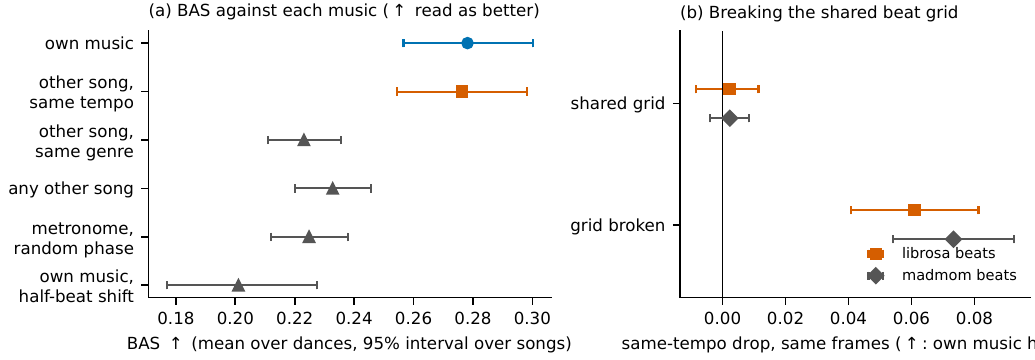}
  \caption{(a) BAS of the 1,408 real AIST++ dances against their own music and five kinds of wrong music. A song at the same tempo scores as high as the dance's own music. (b) The same-tempo drop on the same frames, with the songs' shared beat grid kept and broken, for two beat trackers. 95\% intervals over songs.}
  \label{fig:controls}
\end{figure*}

\begin{table}[t]
  \centering
  \footnotesize
  \setlength{\tabcolsep}{2.5pt}
  \begin{tabular}{@{}lrrrr@{}}
    \toprule
    Music & BAS\,$\uparrow$ & Own & Drop & 95\% CI \\
    \midrule
    Same tempo & 0.2763 & 0.2774 & 0.0011 & $[-0.010, 0.010]$ \\
    Same genre & 0.2231 & 0.2782 & 0.0551 & $[0.039, 0.072]$ \\
    Any other song & 0.2328 & 0.2782 & 0.0454 & $[0.031, 0.060]$ \\
    Metronome & 0.2248 & 0.2782 & 0.0533 & $[0.037, 0.070]$ \\
    Half-beat shift & 0.2010 & 0.2782 & 0.0771 & $[0.052, 0.102]$ \\
    \midrule
    Same tempo, madmom beats & & & 0.0011 & $[-0.004, 0.006]$ \\
    Same tempo, FACT direction & & & 0.0156 & $[0.007, 0.023]$ \\
    \midrule
    Same-tempo drop from 2\,s & & Kept & Broken & 95\% CI \\
    \midrule
    BAS, librosa beats & & 0.0023 & 0.0610 & $[0.041, 0.081]$ \\
    BAS, madmom beats & & 0.0023 & 0.0733 & $[0.054, 0.093]$ \\
    FACT direction & & 0.0062 & 0.0597 & $[0.041, 0.078]$ \\
    F-measure, 70\,ms & & 0.0061 & 0.0718 & $[0.049, 0.095]$ \\
    \bottomrule
  \end{tabular}
  \caption{Top: BAS of the real AIST++ dances against their own music (Own) and five kinds of wrong music, and the drop, Own minus BAS. Bottom: the same-tempo drop with the grid kept and broken, from 2\,s, under four scores (interval: broken grid).}
  \label{tab:controls}
\end{table}

\subsection{Another song at the same tempo scores as high}
\label{sec:same-tempo}

If BAS measured whether a dance follows its song, every kind of wrong music would lower the score.
However, we find that against another song at the same tempo, the real dances score as high as against their own music (\cref{tab:controls}, \cref{fig:controls}a).
The drop is 0.0011, and the upper end of its interval, 0.0102, lies below the margin of 0.0139 by which OpenDance reports its model above the ground truth~\cite{Zhang2025OpenDance}.
The other four kinds of wrong music lower the score, with every interval above zero.
BAS therefore separates a dance's music from music at another tempo or another beat phase, but it does not separate it from another song at the same tempo.
For ranking models on AIST++, this means that a BAS difference of the size of this margin can come from moving on the tempo's beats as well as from following the particular song.

The result does not depend on the beat tracker.
The drop is the same without the 6 songs whose tracked tempo is off, and with madmom's tracker~\cite{Bock2016madmom}.
It depends partly on the direction of the score.
Under FACT's direction, which averages over motion beats, the same-tempo drop is above zero and a little over a quarter of the drop under the other controls (supplement).
Bailando's direction is less sensitive to the song, because a dance with many motion beats places one near every musical beat.

\subsection{Songs of one tempo share a beat grid}
\label{sec:grid}

The same-tempo result suggests that songs of one tempo share their beat times, because BAS uses the music only through them (\cref{eq:bas}).
We measure each song's beat phase as the circular mean of its beat times modulo its beat period.
For 72\% of the 243 pairs of songs that share a tempo and differ in genre, the phases differ by at most a tenth of a beat, against 20\% for phases drawn uniformly.
The note onsets of the recordings share this phase as well, so the grid is a property of the audio rather than of the beat tracker.

We therefore test the explanation by breaking the grid (\cref{sec:controls}).
Scored from 2\,s onward, so that every delayed recording covers the same frames, the same-tempo drop is 0.002 with the grid kept and 0.061 with it broken (\cref{tab:controls}, \cref{fig:controls}b).
It rises by a similar amount with madmom's beats, under FACT's direction, and under a beat-tracking F-measure with a 70\,ms tolerance window of the kind used to evaluate beat trackers~\cite{Davies2011BeatEval}.
We conclude that the shared beat grid is the main cause of the same-tempo result.
The half-beat shift of the dance's own music also lowers the score, so BAS responds to the tempo and the beat phase, both of which songs of one tempo in AIST++ share.

\subsection{Motions without the test music score high}
\label{sec:blind}
A shared beat grid implies that a motion can score high without the test music, and we find that it does (\cref{fig:teaser}).
Under Bailando's protocol, the real test dances score 0.2247 against their own music.
A real dance of another song at the same tempo scores 0.2537 against the same music, above the dances that were recorded to it.
A real dance of any other song scores below them, and the periodic motion with a random phase scores level with them.
With its pauses at the dataset phase, the periodic motion scores 0.5648, which is 2.5 times the score of the real dances (95\% bootstrap interval of the ratio over songs, 1.7 to 3.4).

This motion never receives the test recording: it uses only the labeled tempo and a phase estimated from songs outside the test set.
Other estimates of the dataset phase, circular or from a second tracker, give it a higher score, so 2.5 is our smallest factor.

\subsection{The score depends on the evaluation settings}
\label{sec:settings}

\begin{table}[t]
  \centering
  \footnotesize
  \begin{tabular}{@{}llrr@{}}
    \toprule
    Sequences & Beats & fps & BAS\,$\uparrow$ \\
    \midrule
    Bailando test (40) & Bailando beats & 60 & 0.2247 \\
    Bailando test (40) & librosa beats & 60 & 0.2432 \\
    EDGE test (20) & Bailando beats & 60 & 0.2538 \\
    EDGE test (20) & librosa beats & 60 & 0.2934 \\
    EDGE test (20) & librosa beats & 30 & 0.3632 \\
    All (1,408) & librosa beats & 60 & 0.2782 \\
    All (1,408) & librosa beats & 30 & 0.2811 \\
    \midrule
    \multicolumn{3}{@{}l}{Reported by Bailando~\cite{Siyao2022Bailando}} & 0.2374 \\
    \bottomrule
  \end{tabular}
  \caption{Ground-truth BAS of the real AIST++ dances by sequence list, beats and frame rate. The EDGE test list is the 20-sequence list in EDGE's code.}
  \label{tab:settings}
\end{table}

We find that the ground-truth score changes by up to 0.07 when one of the beat tracker, the frame rate and the list of test sequences changes, and by 0.139 across all rows (\cref{tab:settings}).
BAS uses a Gaussian alignment scale of three frames and a smoothing width of five frames, so both change in seconds with the frame rate, and the musical beats depend on the tracker.
The largest single change comes from halving the frame rate on EDGE's test list.
Over all 1,408 dances the same change averages 0.003, so the choice of a short list can change the score by more than 30 of the 31 margins by which recent papers report the best BAS (supplement).
A comparison between scores from two papers is therefore meaningful only when both papers use the same beat tracker, frame rate and sequence list, and state them.

\subsection{The two measures separate reference motions}
\label{sec:validation}
\begin{table*}[t]
  \centering
  \footnotesize
  \setlength{\tabcolsep}{1.3pt}
  \begin{tabular}{@{}lcccccc@{}}
    \toprule
    & \multicolumn{4}{c}{AIST++} & \multicolumn{2}{c}{Ballroom, 100 tracks} \\
    \cmidrule(lr){2-5} \cmidrule(lr){6-7}
    & BAS\,$\uparrow$ & Undelayed & Above chance (delayed) & Timing response & Above chance (delayed) & Timing response \\
    \midrule
    Real dances, 60 songs & 0.273 & 0.056 {\scriptsize [0.038, 0.074]} & \cellcolor{black!10}0.060 {\scriptsize [0.042, 0.077]} & \cellcolor{black!10}0.179 {\scriptsize [0.161, 0.197]} & -- & -- \\
    Real dances, test clips & 0.244 & 0.020 {\scriptsize [$-$0.013, 0.053]} & 0.019 {\scriptsize [$-$0.017, 0.055]} & \cellcolor{black!10}0.067 {\scriptsize [0.038, 0.096]} & -- & -- \\
    Periodic, dataset phase & 0.782 & 0.563 {\scriptsize [0.346, 0.779]} & $-$0.138 {\scriptsize [$-$0.209, $-$0.066]} & 0 by construction & $-$0.0166 {\scriptsize [$-$0.0389, 0.0056]} & 0 by construction \\
    Periodic, tracker-driven & 0.949 & 0.758 {\scriptsize [0.716, 0.800]} & \cellcolor{black!10}0.611 {\scriptsize [0.433, 0.788]} & \cellcolor{black!10}0.449 {\scriptsize [0.315, 0.583]} & \cellcolor{black!10}0.2261 {\scriptsize [0.1911, 0.2611]} & \cellcolor{black!10}0.3115 {\scriptsize [0.2792, 0.3438]} \\
    \midrule
    Bailando, before tuning & 0.225 & 0.028 {\scriptsize [0.009, 0.047]} & 0.011 {\scriptsize [$-$0.010, 0.031]} & $-$0.001 {\scriptsize [$-$0.008, 0.005]} & 0.0046 {\scriptsize [$-$0.0008, 0.0099]} & 0.0012 {\scriptsize [$-$0.0020, 0.0044]} \\
    Bailando, released & 0.218 & 0.021 {\scriptsize [0.002, 0.041]} & 0.006 {\scriptsize [$-$0.013, 0.025]} & 0.004 {\scriptsize [$-$0.003, 0.010]} & $-$0.0002 {\scriptsize [$-$0.0053, 0.0049]} & 0.0022 {\scriptsize [$-$0.0002, 0.0047]} \\
    \quad trimmed start & -- & 0.011 {\scriptsize [$-$0.007, 0.030]} & \cellcolor{black!10}0.034 {\scriptsize [0.005, 0.062]} & \cellcolor{black!10}0.013 {\scriptsize [0.002, 0.024]} & 0.0039 {\scriptsize [$-$0.0019, 0.0097]} & 0.0007 {\scriptsize [$-$0.0027, 0.0040]} \\
    TM2D & 0.223 & 0.001 {\scriptsize [$-$0.009, 0.011]} & $-$0.003 {\scriptsize [$-$0.012, 0.006]} & 0.000 {\scriptsize [$-$0.004, 0.004]} & $-$0.0007 {\scriptsize [$-$0.0029, 0.0015]} & 0.0002 {\scriptsize [$-$0.0010, 0.0013]} \\
    Danceba & 0.247 & $-$0.005 {\scriptsize [$-$0.039, 0.029]} & 0.002 {\scriptsize [$-$0.008, 0.011]} & $-$0.004 {\scriptsize [$-$0.017, 0.009]} & $-$0.0009 {\scriptsize [$-$0.0064, 0.0046]} & 0.0003 {\scriptsize [$-$0.0027, 0.0032]} \\
    EDGE & 0.273 & 0.038 {\scriptsize [$-$0.002, 0.079]} & \cellcolor{black!10}\textbf{0.049} {\scriptsize [0.023, 0.076]} & \textbf{0.036} {\scriptsize [$-$0.000, 0.073]} & \cellcolor{black!10}\textbf{0.0242} {\scriptsize [0.0202, 0.0283]} & \cellcolor{black!10}0.0095 {\scriptsize [0.0070, 0.0120]} \\
    \quad trimmed start & -- & 0.030 {\scriptsize [0.001, 0.059]} & \cellcolor{black!10}0.039 {\scriptsize [0.008, 0.069]} & 0.035 {\scriptsize [$-$0.008, 0.079]} & \cellcolor{black!10}0.0239 {\scriptsize [0.0195, 0.0282]} & \cellcolor{black!10}\textbf{0.0105} {\scriptsize [0.0082, 0.0128]} \\
    \bottomrule
  \end{tabular}
  \caption{Alignment above chance and net timing response (\cref{sec:measures}) of the reference motions (top) and the released generators (bottom), with 95\% $t$-intervals over songs (AIST++) and tracks (Ballroom). Above chance (delayed) averages audio delayed by 1/4, 1/2 and 3/4 of a beat, and Undelayed uses the original audio. Delays prepend silence, except in the trimmed-start rows. BAS is the conventional score, and every other cell is a difference. Shaded cells have an interval above zero, and bold marks the highest generator value.}
  \label{tab:generators}
\end{table*}

We first validate the two measures on reference motions whose relation to the music is known (\cref{tab:generators}, top).

\paragraph{Real dances.}
The real dances, delayed together with their music, score above zero on both measures.
Over all 60 songs, every interval lies above zero.
The test clips are advanced dances of the 10 test songs, a different set from Bailando's 40 basic test sequences, and advanced dances score lower than basic choreographies on both measures.
With 10 songs, their interval for the first measure includes zero.

\paragraph{Periodic motion at the dataset phase.}
Despite its high BAS, this motion scores above zero on neither measure.
On the original audio it scores far above the metronomes, because it reproduces the phase that the songs share.
Under delay it scores below them, and its timing response is zero by construction.
Delaying the music thus removes the credit for the shared phase, which is the source of its high BAS.

\paragraph{Tracker-driven periodic motion.}
The periodic motion with its pauses at the beats that a tracker finds in the audio it is given scores far above the real dances on both measures.
Both measures thus reward alignment that depends on the audio.

\paragraph{Constructed responses.}
We also check the timing response on the 1,408 real dances shifted by known amounts.
A dance that is not shifted scores $R = 0$, and a dance shifted by half of its music's delay scores between zero and the full value.
Sampling noise does not produce a response either: four samples that EDGE or TM2D generates without a delay, labeled as the four delays, average 0.002 or less.

\subsection{EDGE responds to delayed music on AIST++}
\label{sec:generators}

\begin{figure}[t]
  \centering
  \includegraphics[width=\linewidth]{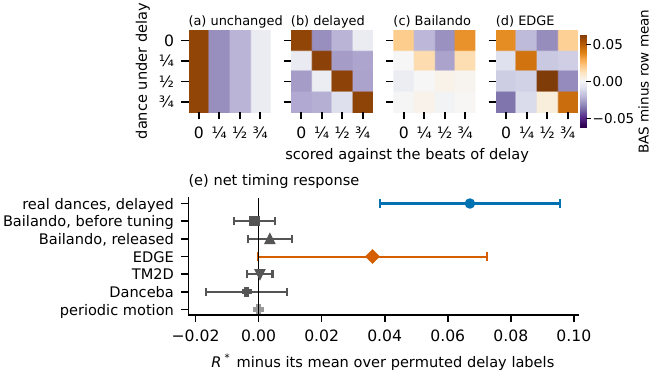}
  \caption{Timing response. (a--d) Mean BAS of the dance made under each audio delay (rows) against the beats of each delay (columns), each row's mean removed, on one color scale: (a) a real dance left unchanged, (b) real dances delayed with their music, (c) Bailando's released model, (d) EDGE. A dance that follows the delay scores highest on the diagonal. (e) Net timing response (\cref{tab:generators}) with 95\% $t$-intervals over the 10 test songs.}
  \label{fig:response}
\end{figure}

We then apply the two measures to the four released generators.
On the 10 AIST++ test songs, EDGE is the only generator that is aligned above chance under delay with both ways of delaying the audio (\cref{tab:generators}, bottom).
With either way, its net timing response is about half that of the real dances on the same clips (\cref{fig:response}).
With eight samples per song, the $t$-interval of this response over the 10 songs lies above zero (0.003 to 0.065), as it does with madmom's beats.
With the four samples of \cref{tab:generators}, it reaches zero.
On the 49 AIST++ songs outside the test set, which the generators were trained on, EDGE's timing response is 0.062 with an interval above zero, while TM2D's is 0.002 (supplement).

EDGE's alignment above chance is at least as high as that of the real test clips (0.049 against 0.019).
The conventional score does not separate EDGE from the other generators in this way: Danceba has the second-highest BAS and scores above zero on neither measure, and the BAS of every generator lies within the interval of the real test clips (0.189 to 0.299).
Under the same procedure, the periodic motion at the dataset phase scores 0.782, over three times the real test clips.

Bailando, TM2D and Danceba are not measurably aligned above chance under delay with prepended silence, and in these main runs they show no timing response with either beat tracker.
Bailando's small alignment on the original audio is not measurable under delay, which is consistent with credit for the shared phase.
We detect no difference between Bailando before and after the fine-tuning stage that rewards beat alignment.
With trimmed starts, however, Bailando's released model scores above zero on both measures (\cref{tab:generators}).
This result depends on the delay method and does not recur on the external tracks (\cref{sec:external}).

\subsection{EDGE passes both measures on external music}
\label{sec:external}

On the 100 external tracks, EDGE passes both measures, and no other generator passes both (\cref{tab:generators}, right).
All six primary comparisons hold after Holm's correction ($p \le 2 \times 10^{-5}$).
The result is robust to the way of delaying the audio: with trimmed starts, EDGE's two values change by at most 0.001.
It also holds under FACT's direction, under the F-measure, with alignment windows of 25, 50 and 100\,ms, and on either half of each dance (supplement).
EDGE's timing response is above zero on 80\% of the tracks, against 50\% for TM2D with the same four samples.
The timing responses of the other generators are at most 0.0022, under a quarter of EDGE's, and none is above zero under the same one-sided test ($p \ge 0.10$), with prepended silence or, for Bailando, with trimmed starts.
With trimmed starts, Bailando before tuning is aligned above chance there (0.011, interval above zero; supplement) and shows no timing response.

\paragraph{Seed poses.}
The three generators without a timing response are the three that require a seed pose, which our delays do not shift.
We therefore repeat the runs of the four seeded checkpoints with a seed pose drawn independently of the delay and, on AIST++, with a seed shifted together with the music.
On the external tracks, none of the four shows a timing response with the independent seed, and EDGE exceeds each of them on both measures ($p < 10^{-6}$).
On AIST++, the two alternative seed poses give Bailando's two checkpoints a small response (at most 0.016, interval above zero), where the fixed seed pose gave none.
TM2D and Danceba again show none.
The fixed seed pose may thus suppress part of Bailando's response on AIST++, but on external tracks it explains none of the gap from EDGE.

\paragraph{Switching the music off.}
BAS changes little when EDGE stops receiving its music, and the two measures detect the change.
EDGE is trained with a branch that receives no music, so the released checkpoint can generate dances without its music input.
Without the music, EDGE keeps 86\% of its BAS on the 10 test songs, and on 20 of the external tracks its BAS is 0.242 against 0.246 with the music.
On these 20 tracks, its timing response becomes exactly zero and its alignment above chance falls from 0.010 to $-0.003$, with the interval of the difference above zero.

\paragraph{Size of the effect.}
On Ballroom, EDGE's alignment above chance is about half and its timing response about a quarter of its AIST++ values, and both are largest for tracks within AIST++'s tempo range.
Ballroom has no recorded dances, so we compare with the tracker-driven periodic motion: EDGE reaches about a tenth of that motion's alignment above chance and 3\% of its timing response.

\section{Discussion}
\label{sec:discussion}

\paragraph{Recommendations.}
We propose four additions to every BAS table, computed with the table's settings.
The first is the alignment above chance of every model on music delayed by a fraction of a beat, beside that of the real dances delayed with their music, so that a shared beat phase receives no credit.
The second is the timing response of every model, which separates a generator that follows the timing of its music from one that keeps its own beat grid.
The third is the BAS of the periodic motion at the dataset phase, which shows what the protocol awards to a motion that never receives the test music.
The fourth is the beat tracker, the frame rate and the list of test sequences, with the ground-truth score computed under these settings (\cref{tab:settings}).
The additions are efficient: the first two require running the model again on delayed music, after which scoring takes minutes on a CPU.

\paragraph{Other datasets.}
The songs of FineDance~\cite{Li2023FineDance} do not share a beat phase.
There, the real dances show a timing response with both beat trackers and in every dance style, while their alignment above chance is not distinguishable from zero, so the timing response is the more sensitive measure on that dataset (supplement).
The music-blind motions and the two measures can be computed on any dataset.

\paragraph{Limitations.}
We study BAS and two related scores, with four generators at their released settings.
On AIST++, the generator comparisons use 10 songs and give estimates with wide intervals, so our conclusions about the generators rest on the 100 external tracks.
We do not measure whether viewers perceive the dances as following their music.

\section{Conclusion}

We find that on AIST++ another song at the same tempo scores as high as a dance's own music under the beat alignment score, and we trace this result to a beat grid that songs of one tempo share.
As a consequence, a periodic motion that uses only the tempo and the dataset phase scores 2.5 times as high as the real dances under a standard protocol.
We therefore propose two simple measures that keep BAS and need neither training nor a reference dance for the music being tested: alignment above chance on delayed music, and the timing response to delayed music.
We validate them on reference motions: the periodic motion, despite its high BAS, scores above zero on neither measure, and the real dances score above zero on both.
Among four released generators, only EDGE passes both, with either way of delaying the audio and on 100 tracks of music outside AIST++.
Together, the two measures allow a BAS table to show whether a model follows its input music or only a beat grid learned from the dataset.
We will release the code, the controls and the per-dance results.
We hope that, with our proposal, future dances are scored against music they were not made for, as well as against the music they were.

\section*{LLM Usage Statement}
The authors used Claude (Anthropic) to assist with research ideation, literature search, coding and writing.
The authors reviewed all of its outputs and take full responsibility for the content of this paper.

{
    \small
    \bibliographystyle{ieeenat_fullname}
    \bibliography{references}
}

\end{document}